\documentclass[preprint,
 superscriptaddress,
 amsmath,amssymb,
 aps,physrev,
]{revtex4-2}

\usepackage{graphicx}% Include figure files
\usepackage{dcolumn}% Align table columns on decimal point
\usepackage{bm}% bold math
\usepackage{xcolor}
\usepackage[colorlinks=true,linkcolor=blue,citecolor=blue,urlcolor=blue]{hyperref}

\newcommand{\AFO}{1A~0535+262}
\newcommand{\nustar}{\textit{NuSTAR}}

\providecommand{\la}{\lesssim}
\providecommand{\ga}{\gtrsim}

\AtBeginDocument{%
}

\begin{document}

%\preprint{Submitted to MNRAS}

\title{Accretion-column structure and surface thermal emission in 1A 0535+262 near the critical luminosity: A Bayesian NuSTAR analysis with the Becker--Wolff model}

\author{Rodrigo R. da Silva}
 \email{Contact author: rodrigo.silva@inpe.br}
\affiliation{Divis\~ao de Astrof\'isica, Instituto Nacional de Pesquisas Espaciais, S\~ao Jos\'e dos Campos, SP 12227-010, Brazil}

\author{Rafael C. R. de Lima}
 \email{rafael.lima@udesc.br}
\affiliation{Universidade do Estado de Santa Catarina, Joinville, SC 89219-710, Brazil}

\author{Jaziel G. Coelho}
 \email{jaziel.coelho@ufes.br}
\affiliation{Divis\~ao de Astrof\'isica, Instituto Nacional de Pesquisas Espaciais, S\~ao Jos\'e dos Campos, SP 12227-010, Brazil}
\affiliation{N\'ucleo de Astrof\'isica e Cosmologia (Cosmo-Ufes) \& Departamento de F\'isica, Universidade Federal do Esp\'irito Santo, Vit\'oria, ES 29075-910, Brazil}

\author{Jos\'e C. N. de Ara\'ujo}
 \email{jcarlos.dearaujo@inpe.br}
\affiliation{Divis\~ao de Astrof\'isica, Instituto Nacional de Pesquisas Espaciais, S\~ao Jos\'e dos Campos, SP 12227-010, Brazil}

\date{\today}

\begin{abstract}
We fit the accretion-column model of Becker \& Wolff (2022, BW22) to a \textit{NuSTAR} observation of the Be/X-ray pulsar 1A~0535+262 during the decay of its 2020 giant outburst, at $L(3\text{--}79\text{ keV}) \simeq 5.6 \times 10^{37}\text{ erg s}^{-1}$, close to the critical luminosity. The fit folds the model through the instrument response over 3--79~keV, includes the cyclotron line, ties the accretion rate to the luminosity via energy conservation, and performs exact Bayesian sampling. Fits of BW22 alone leave a 1~per~cent excess at 5--12~keV. Adding a blackbody from two antipodal spots ($R \simeq 0.5$\text{ km}, $kT_\infty \simeq 3.0$\text{ keV}) carrying $\simeq 7$~per~cent of the accretion luminosity removes this residual ($\chi^2 = 850$ for 1027 data groups). Distinct from BW22 thermal-mound seed photons ($<1$~per~cent of $L$), this component represents surface thermal emission surrounding the column footprint. The spectrum does not distinguish a radiative from a gas-mediated shock. Both configurations yield invariant values for the electron temperature ($kT_e = 7.8 \pm 0.4$\text{ keV}), accretion rate [$\dot{M} = (3.6 \pm 0.4) \times 10^{17}\text{ g s}^{-1}$], and cyclotron line ($E_{\text{cyc}} = 46.4 \pm 0.6$\text{ keV}, width $\sim 15$\text{ keV}). The column radius depends on the shock type ($\simeq 0.3$ or $\simeq 0.09$\text{ km}), with $\sigma_\parallel < 10^{-4}\sigma_{\text{T}}$ in both. Algebraic checks against the BW22 structure equations yield a small impact speed ($k_0 \simeq 0.01$), which cannot power the blackbody. These checks place the gas-mediated column far below the critical luminosity, whereas the radiative column reaches it only if $\sigma_\parallel$ lies near its upper limit.
\end{abstract}

\keywords{X-rays: binaries; stars: neutron; pulsars: individual: 1A~0535+262; accretion, accretion discs; radiative transfer; methods: statistical}

\maketitle

%% ---------------------------------------------------------------------------------------------------------------------------
\section{Introduction}
\label{sec:intro}

In accreting X-ray pulsars, the magnetic field of the neutron star channels the matter of the companion onto the magnetic poles, where it
forms one or two accretion columns \citep{Basko1976,Becker2022}. The field takes control of the flow at several hundred stellar radii.
Cyclotron lines in high-mass X-ray binaries place the surface field between $\sim0.9$ and $\sim8\times10^{12}$\,G \citep{Kim2023}.

The luminosity determines the structure of the column. At low luminosity, Coulomb collisions or a collisionless shock stop the infalling
gas close to the surface. Above a critical luminosity, radiation pressure decelerates the flow in a radiation-dominated shock above the
surface \citep{Langer1982,Basko1976,Becker2012,Mushtukov2015}. The transition leaves a signature in the cyclotron-line energy, which
correlates positively with luminosity below the critical value and negatively above it. \citet{Kong2021} observed this change in \AFO\
during the rise of its 2020 outburst, and the pulse profiles change across the transition as well \citep{Wang2022,Hu2023}.

Two analytical models describe the spectrum formed in the column. \citet{Becker2007} derived the spectrum from thermal and bulk
Comptonization in a radiation-dominated, cylindrical column. \citet{Becker2022}, hereafter BW22, generalized that solution to a conical
column with emission from the walls and the top, and to a velocity profile with a finite impact speed at the surface. The impact speed
lets the model describe both a radiative shock, in which radiation stops the flow, and a gas-mediated shock. BW22 applied the model to
Her~X-1 and X~Persei as example calculations and set the accretion rate from the observed luminosity through the energy budget of the
column (their equation~78). Earlier fits of the cylindrical model exist for several sources \citep{Ferrigno2009,Wolff2016,Thalhammer2021}.
A fit tests such a model only under three conditions: it folds the model through the instrument response over the whole band, it fits the
cyclotron line instead of placing it outside the fitted band, and it ties the accretion rate to the observed luminosity. The last
condition keeps the column parameters out of energetically impossible regions.

\AFO\ is a transient Be/X-ray binary at a distance of $1.79^{+0.08}_{-0.07}$\,kpc, the geometric distance from its \textit{Gaia} EDR3
parallax \citep{BailerJones2021,vandenEijnden2022}. \textit{Ariel~V} discovered it in 1975 \citep{Rosenberg1975,COE1975}. The neutron star
spins with a period of 103\,s \citep{Finger1996,Caballero2007} and orbits the O9.7\,IIIe star HD~245770 \citep{Giangrande1980} in an orbit
of $\simeq110$\,d with eccentricity 0.47 \citep{Finger1996,Coe2006}. The cyclotron line lies at $\sim45$--50\,keV, with a harmonic near
100\,keV \citep{Kendziorra1994,Caballero2007}, and its energy changes with luminosity \citep{Kong2021}. In late 2020 the source went through
a giant outburst that \textit{Insight}-HXMT and \nustar\ monitored \citep{Kong2021,Mandal2022}. \citet{Kong2021} found that the
cyclotron-line energy turns over at a critical luminosity of $\simeq6$--$7\times10^{37}$\,erg\,s$^{-1}$, with different tracks in the rise
and in the decay.

This paper fits BW22 to the \nustar\ observation of 2020 December 3--4, taken in the decay at a luminosity close to the critical value. At
this luminosity the shock type does not follow from the luminosity alone, so the fit covers both a radiative and a gas-mediated shock. The
best fits then undergo tests against the structure equations of BW22, which the spectral fit does not use. Section~\ref{sec:obs} describes
the data, Section~\ref{sec:model} the spectral model and Section~\ref{sec:stat} the statistical method. Section~\ref{sec:results} presents
the results, and Section~\ref{sec:discussion} discusses them and reports the consistency checks.

%% ---------------------------------------------------------------------------------------------------------------------------
\section{Observations and data reduction}
\label{sec:obs}

\nustar\ \citep{Harrison2013} observed \AFO\ on 2020 December 3 and 4 (ObsIDs 90601336002 and 90601336003), with 2.76 and 1.49\,ks of
exposure in FPMA. The source delivered $\simeq1180$\,counts\,s$^{-1}$ in FPMA in the first observation. The reduction used \textsc{heasoft}
6.36 (\textsc{nustardas} v2.1.5) and the \nustar\ CALDB version 20261020, and \texttt{nupipeline} cleaned the event files.

The cleaning applied a status expression for bright sources, \texttt{STATUS==b0000xxx00xx0000}, which keeps real events that the standard
filter flags at high count rates. This 15-bit mask is padded on the left and differs by one bit position from the expression that the
\nustar\ team recommends for bright, hard sources\footnote{\nustar\ FAQ, \url{https://heasarc.gsfc.nasa.gov/docs/nustar/nustar_faq.html}},
\texttt{STATUS==b0000xxx00xxxx000}. The mask rejects events flagged by the reset cut and accepts those that fail the baseline cut. The
recommended expression retains 0.3 per cent more source events in FPMA and 1.0--1.1 per cent more in FPMB, almost independently of energy
(the excess exceeds that above 12\,keV by 0.2--0.5 per cent at 3--5\,keV). The cross-calibration constants absorb most of this difference,
and the remainder falls below the 1 per cent systematic error of the fit (Section~\ref{subsec:likelihood}).

The spectra come from \texttt{nuproducts}, with a source region of 120\,arcsec around the source and a background region of the same radius
at 300\,arcsec, in the direction with the fewest counts. The optimal scheme of \citet{Kaastra2016} groups each of the four spectra (two
observations, FPMA and FPMB) to at least 30 counts per group, and the fit covers 3--79\,keV. The spectra have 263, 262, 250 and 252
groups, 1027 in total.

The extraction withstands changes in these choices. With a phenomenological continuum (blackbody plus cut-off power law with a Gaussian
absorption line), extraction radii of 90 and 150\,arcsec shift the cyclotron-line energy by less than 0.4\,keV, within its statistical
error, and the flux by 0.2 per cent. The standard status filter, in contrast, discards events: it lowers the flux by 6 per cent, lowers the
FPMB/FPMA ratio from 0.96 to 0.90, and raises the line energy by 0.9\,keV. This shift serves as an upper limit to the systematic error from
the reduction.

The flux in 3--79\,keV in the first observation, $1.47\times10^{-7}$\,erg\,cm$^{-2}$\,s$^{-1}$, corresponds to
$L=5.6\times10^{37}$\,erg\,s$^{-1}$ at 1.79\,kpc, and four phenomenological continua agree on this luminosity within one per cent. In
the units of \citet{Kong2021}, who adopted a distance of 2\,kpc and the 2--150\,keV band, the luminosity reaches $\simeq7\times10^{37}$\,erg\,s$^{-1}$
or more, against their critical luminosity of $(6.7\pm0.4)\times10^{37}$\,erg\,s$^{-1}$. \citet{Mandal2022} analysed the same two
observations and measured a flux 13 per cent lower, $1.27\times10^{-7}$\,erg\,cm$^{-2}$\,s$^{-1}$. They placed the observations just
below their critical luminosity of $\sim6\times10^{37}$\,erg\,s$^{-1}$ (3--79\,keV, 2\,kpc). The source therefore sat at the critical
luminosity to within $\sim20$ per cent, in the decay of the outburst.

The response matrices and ancillary files of each spectrum fold every model. The folding code reproduces \textsc{xspec} to
better than $10^{-6}$ for smooth models and for models with lines. Cross-calibration constants multiply the predictions for three of the
four spectra.

%% ---------------------------------------------------------------------------------------------------------------------------
\section{Spectral model}
\label{sec:model}

\subsection{The BW22 accretion column}
\label{subsec:bw22}

BW22 solve the steady-state transport equation for the photon distribution $f(R,\epsilon)$ in a conical column,
\begin{multline}
v \frac{\partial f}{\partial R} = \frac{\epsilon}{3 R^2} \frac{\partial (R^2 v)}{\partial R} \frac{\partial f}{\partial \epsilon} +
\frac{1}{R^2} \frac{\partial}{\partial R} \left( \frac{R^2 c}{3 n_{\rm e} \sigma_\parallel} \frac{\partial f}{\partial R} \right) \\
+ \frac{n_{\rm e} \bar{\sigma} c}{m_{\rm e} c^2} \frac{1}{\epsilon^2} \frac{\partial}{\partial \epsilon} \left[ \epsilon^4 \left( f + k
T_{\rm e} \frac{\partial f}{\partial \epsilon} \right) \right] - \frac{f}{t_{\rm esc}} + Q(R, \epsilon).
\label{eq:transport}
\end{multline}
Here $v$ is the flow velocity and $n_{\rm e}$ the electron density. The cross-sections $\sigma_\parallel$ and $\bar\sigma$ govern the
diffusion along the field and the thermal Comptonization, respectively, and the perpendicular cross-section $\sigma_\perp$ sets the escape
time through the walls, $t_{\rm esc}$. The source term $Q$ describes the seed photons: bremsstrahlung, cyclotron emission and blackbody
radiation from the thermal mound at the base of the column. The velocity profile is
\begin{equation}
v(y) = - v_{\rm ff}(R_*) \left[ \frac{k_\infty^2 (y^3 - 1) + k_0^2}{y^4} \right]^{1/2}, \qquad y\equiv R/R_*,
\label{eq:velocity}
\end{equation}
with $v_{\rm ff}(R_*)=(2GM_*/R_*)^{1/2}$. The constant $k_0$ gives the impact speed in units of the free-fall speed, and $k_\infty$ sets
the velocity far from the star. BW22 use $k_\infty=1$ for the radiative shock of Her~X-1 and $k_\infty=0.244$ for the gas-mediated shock of
X~Persei. This paper fits both values and calls the results the radiative and the gas-mediated configurations.

The model has eight free parameters: the velocity-profile constant $\alpha$, the Comptonization parameter $\psi$, the diffusion parameter
$\xi$, the column half-opening angle $\Theta_1$ (with inner angle $\Theta_2=0$, a filled column), $k_0$, the height of the top of the
column $y_{\rm top}$, the electron temperature $T_{\rm e}$ and the accretion rate $\dot M$. The dimensionless parameters combine the
cross-sections (BW22, equations~38, 44 and 61):
\begin{align}
\alpha &= 3k_\infty^2\,\frac{\Omega}{4\pi}\left(\frac{\dot M}{\dot M_{\rm E}}\right)^{-1}\left(\frac{\sigma_\parallel}{\sigma_{\rm T}}\right)^{-1},
\label{eq:alpha}\\
\psi &= k_\infty^2\,\frac{\Omega}{4\pi}\left(\frac{\dot M}{\dot M_{\rm E}}\right)^{-1}\left(\frac{\bar\sigma}{\sigma_{\rm T}}\right)^{-1}
\left(\frac{kT_{\rm e}}{m_{\rm e}c^2}\right)^{-1},
\label{eq:psi}\\
\xi &= \frac{\Omega}{4\pi\tan\Theta_1}\left(\frac{\dot M}{\dot M_{\rm E}}\right)^{-1}\left(\frac{\sigma_\parallel\sigma_\perp}{\sigma_{\rm T}^2}
\right)^{-1/2}\frac{R_*}{R_{\rm g}},
\label{eq:xi}
\end{align}
with $\Omega=2\pi(1-\cos\Theta_1)$, $\dot M_{\rm E}=4\pi GM_*m_{\rm p}/(\sigma_{\rm T}c)=1.96\times10^{17}$\,g\,s$^{-1}$ and
$R_{\rm g}=GM_*/c^2$. These relations reproduce the cross-sections that BW22 list for Her~X-1 and X~Persei to within 1 per cent. The
fit fixes $M_*=1.4\,M_\odot$, $R_*=10$\,km and the field at $B=5.25\times10^{12}$\,G, which places the cyclotron energy at
$\simeq46.5$\,keV for $1+z=1.305$. The field enters only through the cyclotron seed photons, and a separate component fits the absorption
line (Section~\ref{subsec:other}).

The thermal mound forms the photosphere of the column. Its top, $y_{\rm th}$, lies where the free--free optical depth reaches unity, and
its temperature follows from energy conservation, $T_{\rm th}=(\rho_{\rm th}v_{\rm th}^3/2\sigma_{\rm SB})^{1/4}$ (BW22, section~6.2).
Neither quantity is a free parameter. The mound photons enter over the column cross-section and leave the column only after Comptonization.
BW22 assume no net photon energy flux through the stellar surface (their equation~77).

The analysis uses an independent implementation of BW22. Its photon sources and the assembly of the spectrum equation match the paper
equation by equation (their equations 126--181). The Green's function sums the first 14 spatial eigenmodes, whereas BW22 note that 5--10
terms give three significant figures. One evaluation takes typically 1--1.5\,min (a median of 71--84\,s in the final sampling stages),
with a tail of several minutes. In the final sampling stages, numerical failures affected 7.9 per cent of the evaluations in the radiative configuration and 1.3 per cent in the gas-mediated one, primarily at the boundaries of the parameter space where the numerical solver does not converge. The likelihood treats these failures as zero density (see Section~\ref{subsec:sampling}).

\subsection{Additional components}
\label{subsec:other}

The observed flux is
\begin{multline}
F(E) = \left[F_{\rm BW22}(E)\left(\frac{1.79\,{\rm kpc}}{D}\right)^2 + F_{\rm bb}(E) + F_{\rm Fe}(E)\right]\\
\times G_{\rm cyc}(E)\,e^{-N_{\rm H}\sigma_{\rm ISM}(E)},
\label{eq:flux}
\end{multline}
where $F_{\rm BW22}$ is computed at 1.79\,kpc and scaled with the distance $D$. The multiplicative Gaussian absorption of \textsc{xspec}
(\texttt{gabs}) represents the cyclotron line,
\[
G_{\rm cyc}=\exp\left\{-\frac{s}{\sigma_{\rm cyc}\sqrt{2\pi}}\exp\left[-\frac{(E-E_{\rm cyc})^2}{2\sigma_{\rm cyc}^2}\right]\right\},
\]
with energy $E_{\rm cyc}$, width $\sigma_{\rm cyc}$ and strength $s$. A Gaussian represents the Fe~K$\alpha$ line, which, as in BW22, enters
the spectrum without Comptonization. The absorption follows \texttt{tbabs} \citep{Wilms2000} with $N_{\rm H}$ fixed at the Galactic column
towards the source, $0.59\times10^{22}$\,cm$^{-2}$, as quoted by \citet{Naik2008} and adopted by \citet{Kong2021}. The data do not
constrain $N_{\rm H}$ above 3\,keV.

$F_{\rm bb}$ is a blackbody from two antipodal hot spots on the stellar surface, in the approximation of \citet{Beloborodov2002}. When both
spots are visible, the observed flux does not depend on the viewing geometry:
\begin{equation}
F_{\rm bb}(E) = 1.0344\times10^{-3}\;2u\,\frac{R_{\rm bb}^2}{(D/10\,{\rm kpc})^2}\,\frac{E^2}{\exp(E/kT_\infty)-1},
\label{eq:bb}
\end{equation}
in ph\,cm$^{-2}$\,s$^{-1}$\,keV$^{-1}$, with $E$ and $kT_\infty$ in keV, $R_{\rm bb}$ in km, $u=2GM_*/(R_*c^2)=0.413$ and
$kT_\infty=kT_{\rm loc}(1-u)^{1/2}$. If only one spot is visible, face-on, the factor $2u$ becomes 1 and $R_{\rm bb}$ shrinks by 9 per cent.
The luminosity of the blackbody is $L_{\rm bb}=2\pi R_{\rm bb}^2\sigma_{\rm SB}T_{\rm loc}^4$. The analysis added this component after the
residuals of BW22 alone appeared (Section~\ref{subsec:prereg}).

\subsection{Energy budget}
\label{subsec:energy}

BW22 set the accretion rate from the observed luminosity, and the likelihood imposes the same condition as an extra term,
\begin{equation}
\log_{10}\frac{L_{\rm acc}}{L_X}\sim\mathcal{N}(0,\,0.03),\qquad L_{\rm acc}=\frac{GM_*\dot M}{R_*},
\label{eq:eq78}
\end{equation}
where $L_X=4\pi D^2\int F_{\rm BW22}\,{\rm d}E$ is the luminosity of the column integrated over 0.1--300\,keV, before absorption and without
the Fe line and the blackbody. \citet{Thalhammer2021} impose the same condition with the unabsorbed luminosity of the column. The
tolerance of 0.03\,dex (7 per cent) covers the uncertainty that arises from treating the column emission as isotropic.

%% ---------------------------------------------------------------------------------------------------------------------------
\section{Statistical method}
\label{sec:stat}

\subsection{Likelihood and priors}
\label{subsec:likelihood}

The likelihood is Gaussian in the background-subtracted counts of each group, with variance
$\sigma_i^2=\sigma_{{\rm stat},i}^2+(0.01\,p_i)^2$, where $p_i$ is the predicted count and the second term is a 1 per cent systematic
error. Because the variance depends on the model, the likelihood keeps the normalization $\sum_i\ln\sigma_i^2$:
\begin{equation}
-2\ln\mathcal{L}=\sum_{i=1}^{1027}\left[\frac{(d_i-p_i)^2}{\sigma_i^2}+\ln\sigma_i^2\right]+\left(\frac{\log_{10}(L_{\rm acc}/L_X)}{0.03}\right)^2.
\label{eq:like}
\end{equation}

Table~\ref{tab:priors} lists the priors. For the BW22 parameters the priors are uniform within the ranges of the last round of exploration,
widened whenever the posterior reached an edge. Two exceptions follow from the physics of the parameters. The prior of $\psi$ is
log-uniform, like that of $\alpha$, because $\psi$ is a ratio of cross-sections (equation~\ref{eq:psi}). The range of $\log k_0$ is
$[-3,0]$, because the impact speed cannot exceed free fall, and because the model does not converge for impact speeds much below
$10^{-3}v_{\rm ff}$. The distance has the \textit{Gaia} prior. The cyclotron line has Gaussian priors centred on an early phenomenological
fit to the same data, which later proved to be a local minimum (Section~\ref{subsec:disc_crsf}).

\begin{table}
\caption{Priors. $\mathcal{U}$: uniform; $\mathcal{L}$: log-uniform; $\mathcal{N}(\mu,\sigma)$: Gaussian, truncated to the range in brackets.
Logarithms of dimensional quantities are decimal; $\Theta_1$ is in degrees.}
\label{tab:priors}
\begin{ruledtabular}
\begin{tabular}{lcc}
Parameter & gas-mediated & radiative \\
\hline
$\log\alpha$ & $\mathcal{U}(-1.7,\,2.35)$ & $\mathcal{U}(-1.0,\,1.81)$ \\
$\psi$ & $\mathcal{L}(0.01,\,0.22)$ & $\mathcal{L}(0.10,\,0.75)$ \\
$\Theta_1$ (deg) & $\mathcal{L}(0.61,\,3.16)$ & $\mathcal{L}(0.25,\,0.76)$ \\
$\log k_0$ & $\mathcal{U}(-2.65,\,-0.40)$ & $\mathcal{U}(-3,\,0)$ \\
$y_{\rm top}$ & $\mathcal{U}(1.01,\,3.55)$ & $\mathcal{U}(1.012,\,1.435)$ \\
$\log T_{\rm e}$ (K) & $\mathcal{U}(7.90,\,8.00)$ & $\mathcal{U}(7.90,\,7.973)$ \\
$\xi$ & $\mathcal{U}(0.8,\,3.2)$ & $\mathcal{U}(0.8,\,3.2)$ \\
$\log\dot M$ (g\,s$^{-1}$) & $\mathcal{U}(17.38,\,17.66)$ & $\mathcal{U}(17.37,\,17.69)$ \\
\hline
\multicolumn{3}{l}{Common to both configurations}\\
\hline
$D$ (kpc) & \multicolumn{2}{c}{$\mathcal{N}(1.79,\,0.08)$ [1.5, 2.1]}\\
$E_{\rm cyc}$ (keV) & \multicolumn{2}{c}{$\mathcal{N}(46.55,\,2)$ [32, 60.55]}\\
$\sigma_{\rm cyc}$ (keV) & \multicolumn{2}{c}{$\mathcal{N}(9.55,\,2)$ [2, 18]}\\
strength $s$ (keV) & \multicolumn{2}{c}{$\mathcal{U}(0,\,40)$}\\
$E_{\rm Fe}$; $\sigma_{\rm Fe}$ (keV) & \multicolumn{2}{c}{$\mathcal{U}(6.2,\,6.8)$; $\mathcal{U}(0.01,\,0.8)$}\\
$N_{\rm Fe}$ (ph\,cm$^{-2}$\,s$^{-1}$) & \multicolumn{2}{c}{$\mathcal{U}(0,\,3)$}\\
calibration constants & \multicolumn{2}{c}{$\mathcal{U}(0.8,\,1.2)$}\\
$kT_{\rm loc}$ (keV) & \multicolumn{2}{c}{$\mathcal{U}(0.5,\,15)$}\\
$R_{\rm bb}$ (km) & \multicolumn{2}{c}{$\mathcal{L}(0.01,\,10)$}\\
\end{tabular}
\end{ruledtabular}
\end{table}

\subsection{Sampling with the exact model}
\label{subsec:sampling}

A single evaluation of BW22 takes more than a minute, which rules out standard Markov chain Monte Carlo (MCMC) for sampling the posterior
in reasonable time. An emulator of the model could not reach the 1 per cent precision of the data. The method therefore splits the 20
parameters into the eight BW22 parameters, $\boldsymbol\theta$, and twelve inexpensive ones, $\boldsymbol\phi$ (distance, lines,
calibration and blackbody), which only rescale or add to a fixed BW22 spectrum. For each $\boldsymbol\theta$, one model evaluation
suffices, and importance sampling integrates $\boldsymbol\phi$ with 2000 draws from a Student-$t$ distribution ($\nu=5$) centred on the
conditional maximum, with 1.2$^2$ times the inverse Hessian as covariance. This procedure yields an unbiased estimate
$\hat Z(\boldsymbol\theta)$ of the marginal posterior density of $\boldsymbol\theta$, with a scatter of 0.02 in $\ln\hat Z$ at the
maximum. Any algorithm that substitutes $\hat Z(\boldsymbol\theta)$ for the exact density targets the exact posterior
\citep{AndrieuRoberts2009,Tran2014}, and the importance weights also supply the $\boldsymbol\phi$ of each point.

A pseudo-marginal MCMC with $\simeq60$ chains per configuration came first. The chains mixed slowly, with autocorrelation times of
$\sim100$ steps, and single chains stalled for long periods in poorly visited tails. After 1440 steps, the rank-normalized $\hat R$
\citep{Vehtari2021} of the radiative configuration reached 1.15. This value exceeds the pre-registered criterion of 1.05 and the value of
1.01 that \citet{Vehtari2021} recommend, so the posterior does not rely on the chains.

Incremental mixture importance sampling \citep[IMIS;][]{RafteryBao2010}, adapted to the estimated density, produced the posterior instead.
IMIS starts from a Student-$t$ mixture fitted to the chains and adds components around the points of largest weight until the importance
weights stabilize. The components are Student-$t$ distributions ($\nu=5$) truncated to the prior range. A final stage then draws new points
from the frozen mixture, and these points, weighted by $\hat Z(\boldsymbol\theta)/q(\boldsymbol\theta)$, form the posterior sample. A failed
model evaluation receives zero weight. Each configuration has two final stages, with independent draws and seeds: 8076 and 13652 points for
the gas-mediated shock, and 12694 and 19841 points for the radiative shock. The posterior combines the points of both stages, each weighted
by its own proposal.

The protocol fixed the acceptance criterion before the final stages. It requires a Kish effective sample size \citep{Kish1965,Elvira2022}
${\rm ESS}\geq400$ and a Pareto shape $\hat k<0.7$ for the tail of the weights \citep{Vehtari2024}. The gas-mediated configuration passes,
with ${\rm ESS}=502$ and $\hat k=0.46$. The radiative configuration fails, with ${\rm ESS}=110$ and $\hat k=0.62$, and its heaviest
points lie near corners of the prior range. The radiative results carry their Monte Carlo errors, which stay small compared with the
posterior widths (for example, 0.0011 in $\log T_{\rm e}$, 0.004 in $\log\dot M$ and 0.007\,km in $R_{\rm bb}$, against widths of 0.008,
0.05 and 0.05\,km). The two final stages of each configuration agree within their Monte Carlo errors in all quantities, which is the
importance-sampling analogue of $\hat R$ (the Appendix). The posterior medians of the discarded MCMC agree with the
importance-sampling results.

\subsection{Protocol and decisions taken after seeing the data}
\label{subsec:prereg}

The analysis followed a protocol written before the first chain, with amendments recorded as they occurred. Four decisions came after
the results were known, and they affect the interpretation:
\begin{enumerate}
\item The protocol modelled the misfit of BW22 with a Gaussian-process discrepancy term in energy, common to the four spectra. The
discrepancy concentrated in a hump at $\simeq10$\,keV, whose amplitude scaled with the prior ceiling of the discrepancy, while
$\log T_{\rm e}$ stayed at $7.95\pm0.03$. The blackbody of Section~\ref{subsec:other} then entered as an explicit model for the hump and
replaced the discrepancy term.
\item The two final IMIS stages merged after both stages of the gas-mediated configuration had been evaluated. Each stage alone
narrowly failed the criterion (ESS 385 and 242; Table~\ref{tab:finais}).

\item The authors set the priors on $\psi$ and $k_0$ from the physics of the parameters after the posteriors were known. These priors move
the posterior medians of the quantities in Table~\ref{tab:posterior} by at most 0.24 standard deviations (0.11 for the gas-mediated shock),
and they move $\psi$ and $\log k_0$ themselves by up to 0.4 standard deviations.
\item \label{item:adopted} The adopted values report no precision smaller than the difference between the two shock configurations
(Table~\ref{tab:adopted}). They take the gas-mediated configuration as the reference and widen the intervals to cover the radiative one.
\end{enumerate}

%% ---------------------------------------------------------------------------------------------------------------------------
\section{Results}
\label{sec:results}

\subsection{Fit quality}
\label{subsec:fit}

\begin{figure*}
\includegraphics[width=\textwidth]{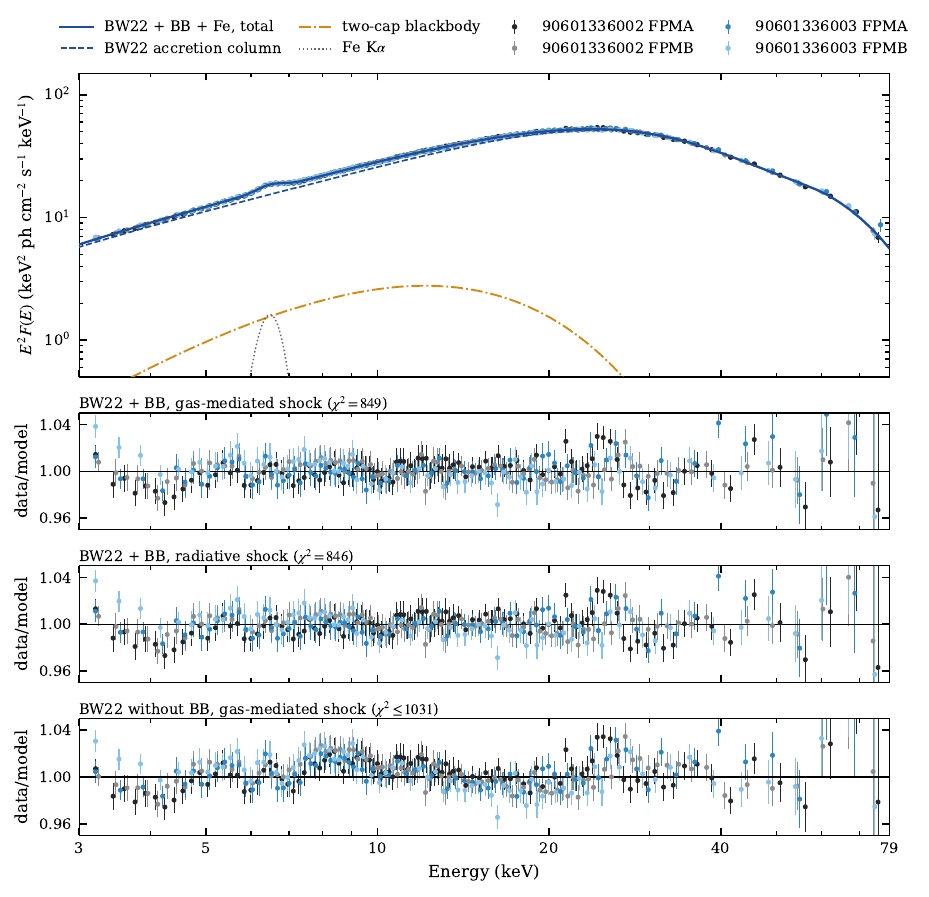}
\caption{Top: unfolded spectrum of the four \nustar\ spectra with the best fit of the gas-mediated configuration and its components. The
points are the data divided by the folded model and multiplied by the model flux, rebinned for display only. Lower panels: data/model for the
best fits of BW22 plus blackbody in the two configurations, and for the best fit found for BW22 alone (gas-mediated). Error bars include the
1 per cent systematic error.}
\label{fig:espectro}
\end{figure*}

BW22 plus a blackbody fits the data well in both configurations (Fig.~\ref{fig:espectro}). The fits reach $\chi^2=849.5$ (gas-mediated)
and 845.6 (radiative) for 1027 groups and 20 free parameters, and the residuals stay below 0.5 per cent in every energy band from 3 to
79\,keV. The energy budget closes: $L_X/L_{\rm acc}$ equals 1.015 and 0.987 at the two maxima, within 0.25 standard deviations of
equation~(\ref{eq:eq78}). A reduced $\chi^2$ of 0.84 lies below one, which indicates that the 1 per cent systematic error is somewhat
generous.

The data require the blackbody. Without it, the best fits found have $\chi^2=1031.3$ (gas-mediated) and 1275.5 (radiative). The
optimization did not converge in this case, so these values are upper limits to the minimum $\chi^2$. The gas-mediated fit leaves an
excess of $+0.6$ to $+1.1$ per cent at 5--12\,keV, with the same shape as the hump that the discrepancy term found. The radiative fit
leaves $+5$ per cent at 55--79\,keV and violates the energy budget by 4 standard deviations. In both fits, the cyclotron line widens to
the upper edge of its range (18\,keV) and absorbs part of the misfit. With two additional parameters, the blackbody lowers $\chi^2$ by 182
and 430. Because the fits without the blackbody did not converge, these differences are upper limits to the improvement, but the
structured residuals in Fig.~\ref{fig:espectro} do not depend on that limitation.

\subsection{The shock configuration}
\label{subsec:shock}

\begin{figure*}
\includegraphics[width=0.92\textwidth]{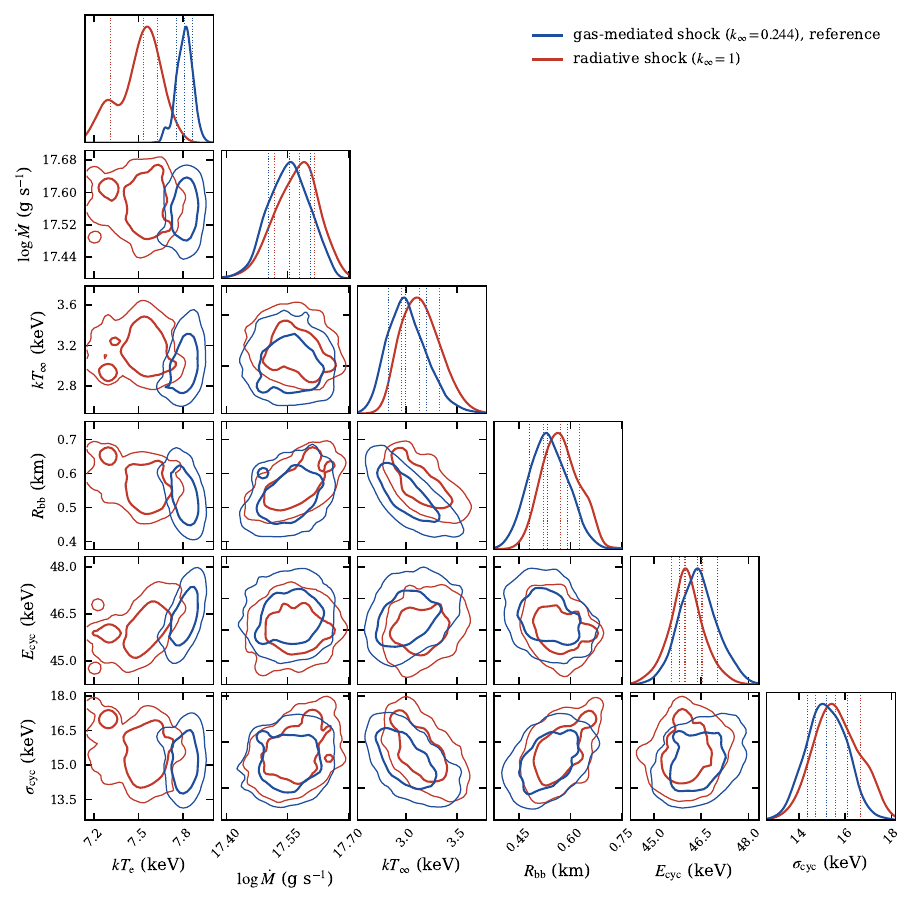}
\caption{Posterior of the quantities set by the spectrum, for the gas-mediated (blue) and radiative (red) configurations: electron
temperature, accretion rate, temperature at infinity and radius of the blackbody, and energy and width of the cyclotron line. Contours
enclose 68 and 95 per cent; dotted lines mark the 16, 50 and 84 per cent quantiles. The radiative posterior is noisier
(${\rm ESS}=110$, against 502).}
\label{fig:corner}
\end{figure*}

The two configurations fit equally well. The maxima differ by $\Delta\ln\mathcal{P}=0.76$ in favour of the radiative shock, and the
configurations have the same number of parameters. The spectrum therefore cannot distinguish a radiative from a gas-mediated shock at this
luminosity. The physical quantities that the spectrum sets are nearly the same in both configurations (Table~\ref{tab:posterior},
Fig.~\ref{fig:corner}), whereas the column geometry differs (Section~\ref{subsec:column}).

\begin{table}
\caption{Posterior medians and 16--84 per cent intervals of the quantities set by the spectrum, for the two shock configurations. The gas-mediated shock ($k_\infty=0.244$) is the reference (Section~\ref{subsec:sampling}); the radiative shock ($k_\infty=1$) is shown alongside. The adopted values in Table~\ref{tab:adopted} widen the electron temperature and the blackbody luminosity to cover both configurations. $D$ is not measured: its posterior reproduces the \textit{Gaia} prior.}
\label{tab:posterior}
\begin{ruledtabular}
\begin{tabular}{lcc}
Quantity & gas-mediated & radiative \\
\hline
$\log T_{\rm e}$ (K) & $7.958^{+0.003}_{-0.003}$ & $7.942^{+0.006}_{-0.013}$ \\
$kT_{\rm e}$ (keV) & $7.82^{+0.05}_{-0.06}$ & $7.53^{+0.10}_{-0.22}$ \\
$\log\dot M$ (g\,s$^{-1}$) & $17.55^{+0.05}_{-0.05}$ & $17.58^{+0.04}_{-0.06}$ \\
$kT_\infty$ (keV) & $3.00^{+0.21}_{-0.17}$ & $3.13^{+0.20}_{-0.17}$ \\
$kT_{\rm loc}$ (keV) & $3.91^{+0.27}_{-0.23}$ & $4.09^{+0.26}_{-0.23}$ \\
$R_{\rm bb}$, two caps (km) & $0.53^{+0.06}_{-0.05}$ & $0.57^{+0.06}_{-0.05}$ \\
$L_{\rm bb}/L_{\rm acc}$ & $0.066^{+0.010}_{-0.010}$ & $0.084^{+0.019}_{-0.010}$ \\
$E_{\rm cyc}$ (keV) & $46.4^{+0.6}_{-0.6}$ & $46.0^{+0.5}_{-0.4}$ \\
$\sigma_{\rm cyc}$ (keV) & $15.2^{+0.9}_{-0.8}$ & $15.6^{+1.1}_{-0.9}$ \\
strength (keV) & $18.0^{+2.4}_{-2.4}$ & $20.3^{+4.5}_{-2.4}$ \\
$E_{\rm Fe}$ (keV) & $6.45^{+0.02}_{-0.02}$ & $6.44^{+0.02}_{-0.03}$ \\
$\sigma_{\rm Fe}$ (keV) & $0.33^{+0.03}_{-0.03}$ & $0.33^{+0.03}_{-0.03}$ \\
$N_{\rm Fe}$ ($10^{-2}$\,cm$^{-2}$\,s$^{-1}$) & $3.26^{+0.23}_{-0.19}$ & $3.31^{+0.21}_{-0.19}$ \\
$D$ (kpc) & $1.79^{+0.08}_{-0.08}$ & $1.79^{+0.08}_{-0.07}$ \\
$C_{\rm 002B}$ & $0.960^{+0.001}_{-0.002}$ & $0.960^{+0.001}_{-0.001}$ \\
$C_{\rm 003A}$ & $0.989^{+0.002}_{-0.002}$ & $0.989^{+0.001}_{-0.002}$ \\
$C_{\rm 003B}$ & $0.956^{+0.002}_{-0.002}$ & $0.956^{+0.001}_{-0.001}$ \\
\hline
$\chi^2_{\max}$ (1027 groups) & 849.5 & 845.6 \\
$\ln\mathcal{P}_{\max}$ & -4562.63 & -4561.87 \\
ESS; $\hat k$ & 502; 0.46 & 110; 0.62 \\
\end{tabular}
\end{ruledtabular}
\end{table}

\subsection{Electron temperature, accretion rate and blackbody}
\label{subsec:measured}

The electron temperature is the best-determined quantity. The posterior gives $\log T_{\rm e}=7.958\pm0.003$ in the gas-mediated
configuration and $7.942^{+0.006}_{-0.013}$ in the radiative one. The difference between the configurations, 0.016, amounts to five times
the statistical width of the gas-mediated result and is comparable to that of the radiative result, so it sets the adopted value,
$\log T_{\rm e}=7.96\pm0.02$ ($kT_{\rm e}=7.8\pm0.4$\,keV). The accretion rate is $\log\dot M=17.55\pm0.05$ in both configurations,
i.e. $\dot M=(3.6\pm0.4)\times10^{17}$\,g\,s$^{-1}$, and the energy budget and the distance prior fix it mostly.

The blackbody has $kT_\infty=3.00^{+0.21}_{-0.17}$\,keV ($kT_{\rm loc}=3.9$\,keV at the surface) and $R_{\rm bb}=0.53^{+0.06}_{-0.05}$\,km
for two spots (0.48\,km for one spot), with $L_{\rm bb}/L_{\rm acc}=0.066\pm0.010$. The radiative configuration gives a slightly hotter,
larger and more luminous blackbody. All differences remain within one standard deviation, except for $L_{\rm bb}/L_{\rm acc}=0.084$. The
adopted value is $0.07\pm0.02$.

\begin{table}
\caption{Adopted values. The reference is the gas-mediated configuration, with intervals widened where needed to cover the radiative
configuration (Section~\ref{subsec:prereg}, item~\ref{item:adopted}).}
\label{tab:adopted}
\begin{ruledtabular}
\begin{tabular}{lc}
Quantity & Value \\
\hline
$\log T_{\rm e}$ (K) & $7.96\pm0.02$ \\
$kT_{\rm e}$ (keV) & $7.8\pm0.4$ \\
$\dot M$ ($10^{17}$\,g\,s$^{-1}$) & $3.6\pm0.4$ \\
$kT_\infty$ (keV) & $3.00^{+0.21}_{-0.17}$ \\
$R_{\rm bb}$, two spots (km) & $0.53^{+0.06}_{-0.05}$ \\
$L_{\rm bb}/L_{\rm acc}$ & $0.07\pm0.02$ \\
$E_{\rm cyc}$ (keV) & $46.4\pm0.6$ \\
$\sigma_{\rm cyc}$ (keV) & $15.2^{+0.9}_{-0.8}$ \\
\end{tabular}
\end{ruledtabular}
\end{table}

\subsection{The cyclotron line}
\label{subsec:crsf}

The cyclotron line lies at $E_{\rm cyc}=46.4\pm0.6$\,keV, with a width $\sigma_{\rm cyc}=15.2^{+0.9}_{-0.8}$\,keV and an optical depth at
the centre $s/(\sigma_{\rm cyc}\sqrt{2\pi})\simeq0.47$. The width exceeds the centre of its prior, $\mathcal{N}(9.55,2)$, by 2.8 standard
deviations. That prior came from an early \textsc{xspec} fit of a blackbody plus cut-off power law to the same data, and
Section~\ref{subsec:disc_crsf} discusses the offset.

\subsection{Column parameters and cross-sections}
\label{subsec:column}

\begin{table}
\caption{Column parameters of the BW22 model. They depend on the shock configuration and are not combined. Medians and 16--84 per cent intervals; one-sided limits are at the 97.5 per cent level (2.5 or 97.5 per cent quantiles). The cross-sections follow from the parameters through equations~(\ref{eq:alpha})--(\ref{eq:xi}). Parameters marked $\dagger$ are limited by the prior support (Fig.~\ref{fig:coluna}).}
\label{tab:coluna}
\begin{ruledtabular}
\begin{tabular}{lcc}
Parameter & gas-mediated & radiative \\
\hline
$\psi$ & $0.049^{+0.011}_{-0.008}$ & $0.323^{+0.078}_{-0.094}$ \\
$\Theta_1$ (deg) & $1.82^{+0.31}_{-0.45}$ & $0.51^{+0.11}_{-0.08}$ \\
$r_0=R_*\Theta_1$ (m) & $318^{+54}_{-78}$ & $89^{+18}_{-13}$ \\
$\alpha$ & $>0.26$ & $>0.28$ \\
$y_{\rm top}$ $\dagger$ & $2.39^{+0.79}_{-0.68}$ & $1.25^{+0.11}_{-0.13}$ \\
$\log k_0$ $\dagger$ & $-1.5^{+0.9}_{-0.8}$ & $-1.4^{+0.9}_{-1.1}$ \\
$\xi$ $\dagger$ & $2.0^{+0.8}_{-0.8}$ & $2.2^{+0.7}_{-0.9}$ \\
$\sigma_\parallel/\sigma_{\rm T}$ & $<9.3\times10^{-5}$ & $<9.5\times10^{-5}$ \\
$\log(\bar\sigma/\sigma_{\rm T})$ & $-2.01^{+0.17}_{-0.21}$ & $-2.63^{+0.11}_{-0.15}$ \\
$\log(\sigma_\perp/\sigma_{\rm T})$ & $1.5^{+0.8}_{-0.8}$ & $0.3^{+0.6}_{-0.8}$ \\
\end{tabular}
\end{ruledtabular}
\end{table}

\begin{figure*}
\includegraphics[width=\textwidth]{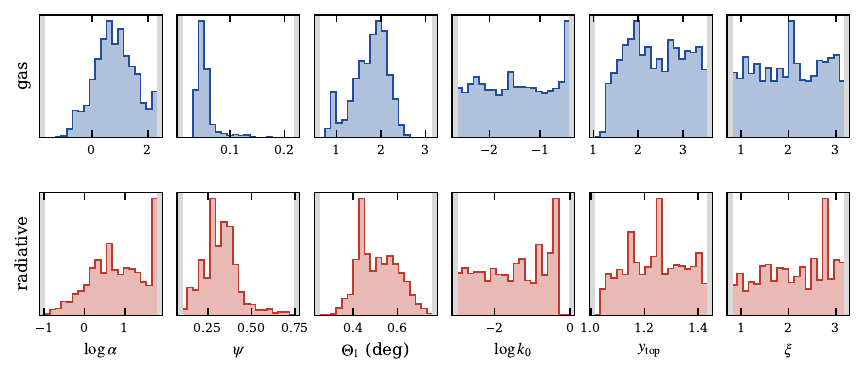}
\caption{Marginal posteriors of the BW22 column parameters for the two configurations. Each horizontal axis spans the prior range
of Table~\ref{tab:priors}; the grey bands at the edges lie outside it. A histogram that stays high at an edge is truncated by the prior:
$\psi$ and $\Theta_1$ are determined, $\alpha$ has only a lower limit, and $k_0$, $y_{\rm top}$ and $\xi$ fill or reach the prior range.}
\label{fig:coluna}
\end{figure*}

The column parameters depend on the shock configuration (Table~\ref{tab:coluna} and Fig.~\ref{fig:coluna}). The Comptonization parameter
equals $\psi=0.049^{+0.011}_{-0.008}$ for the gas-mediated shock and $0.32^{+0.08}_{-0.09}$ for the radiative shock. The column half-angle
equals $\Theta_1=1.8^{+0.3}_{-0.4}$\,deg and $0.51^{+0.11}_{-0.08}$\,deg, respectively, which gives a column radius $r_0=R_*\Theta_1$ of
$\simeq320$ and $\simeq90$\,m. The parameter $\alpha$ has only a lower limit, $\alpha>0.26$--0.28 (97.5 per cent), and reaches the upper
edge of its range in both configurations. The data leave the other parameters unconstrained: $\xi$ and $k_0$ fill their ranges, and
$y_{\rm top}$ extends to the upper edge (3.55 and 1.435). The analysis does not interpret these three parameters.

Equations~(\ref{eq:alpha})--(\ref{eq:xi}) turn the column parameters into cross-sections. The lower limit on $\alpha$ becomes an upper
limit $\sigma_\parallel/\sigma_{\rm T}<1\times10^{-4}$ in both configurations ($9.3$ and $9.5\times10^{-5}$). The posterior medians, 3.6
and $5.4\times10^{-6}$, lie 12--19 times below the value that BW22 found for Her~X-1 ($6.7\times10^{-5}$). The Comptonization
cross-section reaches $\bar\sigma/\sigma_{\rm T}\simeq0.010$ (gas-mediated) and 0.0023 (radiative), against $5.9\times10^{-4}$ for
Her~X-1. The perpendicular cross-section, $\sigma_\perp/\sigma_{\rm T}\simeq30$ and $\simeq2$, inherits the width of $\xi$ and spans more
than an order of magnitude.

%% ---------------------------------------------------------------------------------------------------------------------------
\section{Discussion}
\label{sec:discussion}

\subsection{The blackbody and the thermal mound}
\label{subsec:disc_bb}

\begin{figure*}
\includegraphics[width=\textwidth]{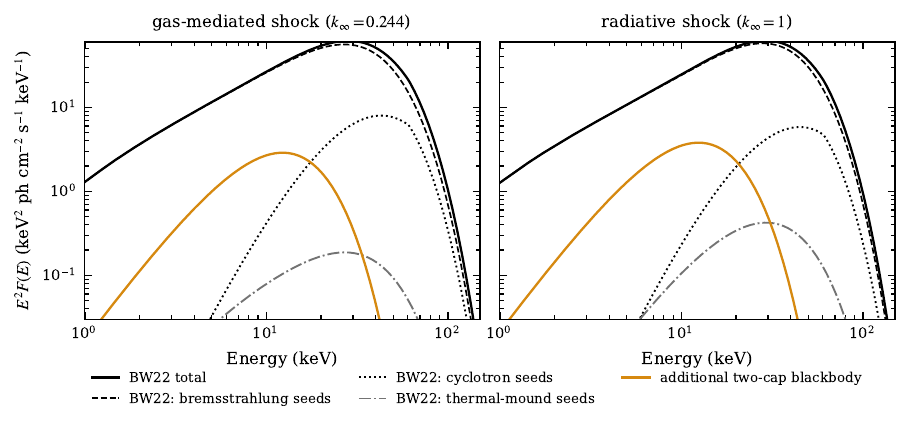}
\caption{Components of the BW22 spectrum at the best fit of each configuration, by seed-photon process, compared with the additional
blackbody (unabsorbed, without the cyclotron line). The thermal-mound seeds, which BW22 inject as blackbody radiation at the base of the column,
emerge Comptonized and carry 0.3--0.6 per cent of the column luminosity; the additional blackbody carries 6--9 per cent.}
\label{fig:componentes}
\end{figure*}

The additional blackbody needs a justification, because BW22 already contain thermal seed photons. The two components differ
(Fig.~\ref{fig:componentes}). At the best fits, the top of the BW22 thermal mound lies 41\,m (gas-mediated) and 6.5\,m (radiative) above
the surface, with $kT_{\rm th}=1.9$ and 4.4\,keV over the column cross-section ($r=356$ and 102\,m). The seed luminosity of the mound,
$\pi r^2\sigma_{\rm SB}T_{\rm th}^4$, equals $5.7\times10^{34}$ and $1.3\times10^{35}$\,erg\,s$^{-1}$, and after Comptonization the mound
photons carry 0.28 and 0.55 per cent of the column luminosity. The additional blackbody carries 6.4 and 8.6 per cent, which is 40--75 times
the mound seed luminosity, and it radiates from an area 4--57 times larger than the top of the mound. In the gas-mediated configuration,
it is also twice as hot as the mound. BW22 leave neither the temperature nor the area of the mound free, and no fit without the blackbody
comes close to the data (Section~\ref{subsec:fit}). The mound therefore cannot play the role of the additional blackbody.

The model excludes by construction the emission from the surface outside the column footprint, because BW22 assume no net photon energy
flux through the stellar surface. The additional blackbody represents that emission, and the data allow two origins for it. In the first,
the column heats the surface. For isotropic emission close to the surface, half of the column luminosity strikes the neutron star (more if
the emission is beamed towards it, and $\sim10$ per cent for a height $\sim R_*$), and the illuminated layers heat to the Compton
temperature of the radiation, a few keV \citep{Poutanen2013}. In the second, $\simeq7$ per cent of $\dot M$ lands outside the column
footprint.

Three caveats qualify this interpretation. First, reprocessing alone cannot explain the blackbody. If the surface only absorbed and
re-emitted the column radiation, and half of the column luminosity struck the surface, then 13 (gas-mediated) to 17 (radiative) per cent
of the intercepted luminosity would have to thermalize. A pure hydrogen atmosphere at 1--3\,keV thermalizes only 1--4 per cent of an
incident 5\,keV blackbody \citep[their footnote~1]{Poutanen2013}. Reprocessing therefore falls short by a factor of three or more, and by
about two even if all the column emission struck the surface. Second, the column and the blackbody together emit 1.07--1.08 times the
accretion luminosity, one standard deviation above the tolerance of the energy budget, which constrains only the column. Third, the
blackbody radiates close to the magnetic Eddington limit. The local flux at the best fit,
$\sigma_{\rm SB}T_{\rm loc}^4\simeq2.9\times10^{26}$\,erg\,cm$^{-2}$\,s$^{-1}$, equals 13 times the Eddington flux for Thomson scattering at
the surface for solar composition ($\kappa=0.34$\,cm$^2$\,g$^{-1}$), and 16 times for pure hydrogen. Below the cyclotron energy, the
scattering cross-section of extraordinary-mode photons shrinks by $\sim(E/E_B)^2$ \citep{Mushtukov2015b}. For a blackbody at 4\,keV and
$E_B\simeq61$\,keV at the surface, the flux-weighted reduction equals $\simeq0.085$, which raises the magnetic Eddington flux to $\sim12$
times the Thomson value. The spots would then radiate at about that limit, or somewhat above it for pure hydrogen.

Phenomenological fits to this outburst also require thermal components besides the Comptonized continuum. \citet{Mandal2022} fitted a
blackbody of $kT\simeq6$\,keV with a cut-off power law in seven \nustar\ observations, and \citet{Kong2021} used two blackbodies with a
cut-off power law in the \textit{Insight}-HXMT data. The temperatures depend on the continuum and do not compare directly with the values
above, but these fits show that a thermal component appears whichever continuum is used.

\subsection{The width of the cyclotron line}
\label{subsec:disc_crsf}

\begin{figure}
\includegraphics[width=\columnwidth]{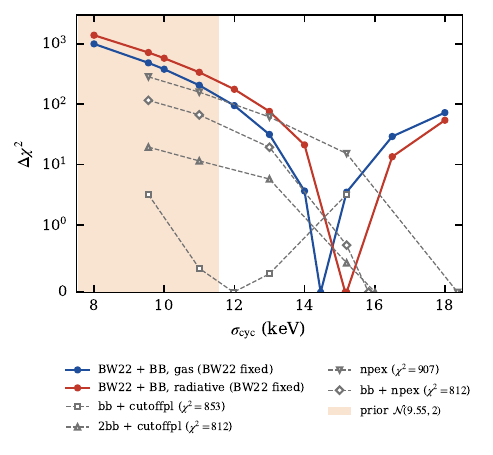}
\caption{$\Delta\chi^2$ against the width of the cyclotron line. Solid: BW22 plus blackbody with the BW22 continuum fixed at the best fit
and the other inexpensive parameters re-optimized (an upper limit to the true profile). Dashed: phenomenological continua with the same
data, responses and systematic error. The shaded band is the prior.}
\label{fig:crsf}
\end{figure}

The posterior width of the cyclotron line, 15\,keV, exceeds the prior centre by 2.8 standard deviations, and a test confirms that it comes
from the data (Fig.~\ref{fig:crsf}). With the same data, responses and systematic error, the phenomenological continua that fit best give
$\sigma_{\rm cyc}\simeq16$\,keV. These continua are two blackbodies plus a cut-off power law (the model of \citealt{Kong2021}) and a
blackbody plus \texttt{npex} ($\chi^2=812$).

The prior itself came from an early \textsc{xspec} fit that was a local minimum. That fit used a blackbody ($kT\simeq1$\,keV) plus a
cut-off power law and gave $\sigma_{\rm cyc}=9.55$\,keV. A refit of the same continuum reaches a $\chi^2$ lower by 160, with a hotter
blackbody ($kT\simeq7$\,keV) and $\sigma_{\rm cyc}\simeq12$\,keV. It still fits worse than the two best continua ($\Delta\chi^2=+41$), and
its width remains loosely constrained. Across these continua the width ranges from 12 to 18\,keV, wider than the prior. With the BW22
continuum fixed at the best fit, the conditional minimum lies at 14.6 (gas-mediated) and 15.3\,keV (radiative), and a width of 9.55\,keV
costs $\Delta\chi^2=484$ and 718. BW22 is not refitted in this test, so these costs are upper limits to the true profile, but they leave
no doubt about the direction.

Published widths are smaller, but those studies used different continua and bands. \citet{Kong2021} measured $11\pm1$\,keV on 2020
December 7 with \textit{Insight}-HXMT in 2--120\,keV, fitting the harmonic as well. \citet{Mandal2022} found $11.2\pm2.4$ and
$9.9\pm2.2$\,keV for the two observations analysed here, using a blackbody plus cut-off power law, and this result agrees with the 12\,keV
that the same continuum gives in the present fit. The \nustar\ band stops at 79\,keV, where the upper wing of the line and the cut-off of
the continuum are degenerate. The prior is therefore narrower than the continuum dependence of the width, and it pulls the width down by
$\simeq1$\,keV. Reweighting the posterior to broad priors on $\sigma_{\rm cyc}$ moves $kT_\infty$ by $-4$ per cent and $R_{\rm bb}$ by
$+5$ per cent, within one standard deviation, and leaves $T_{\rm e}$ and $\dot M$ unchanged.

\subsection{Consistency of the best fits with the BW22 structure equations}
\label{subsec:checks}

The spectrum constrains only part of the BW22 parameters, so the best fits underwent a test against the structure equations of BW22 that
the spectral fit does not use. BW22 performed a fuller version of this test for Her~X-1 and X~Persei (their section~9). They integrated
the proton energy and momentum equations through the column and compared the resulting velocity with the imposed profile of
equation~(\ref{eq:velocity}), and they compared the fitted cross-sections with the vacuum-modified cross-sections of the two polarization
modes. The integration needs the radiation-pressure profile of the model spectrum and an assumption about Coulomb coupling, so it lies
outside this paper. Four algebraic checks replace it, and they use only numbers from this paper: the column radius and the mound
properties of Section~\ref{subsec:disc_bb}, and the medians and limits of Tables~\ref{tab:posterior} and~\ref{tab:coluna}. The checks
set $\dot M$ to the posterior median of each configuration. Their accuracy is $\sim10$ per cent, which the rounding of the published
values sets, and they describe the best-fit point, not the whole posterior. The script that reproduces them accompanies the paper.

\subsubsection{Thermal mound and impact speed}

The equations that fix the thermal mound in BW22 (their equations~145--155) give the first check. Energy conservation determines the
temperature,
\begin{equation}
\sigma_{\rm SB}T_{\rm th}^4=\tfrac12 J_{\rm th}\,v_{\rm th}^2,\qquad J_{\rm th}=\frac{\dot M}{\Omega R_{\rm th}^2},
\label{eq:mound_energy}
\end{equation}
and the condition that the free--free optical depth across the column equals unity determines the height,
\begin{equation}
b\,R_{\rm th}\,\alpha^{\rm ff}_{\rm R}=1,\qquad \alpha^{\rm ff}_{\rm R}=A_0\,T_{\rm th}^{-7/2}\rho_{\rm th}^2,\qquad \rho_{\rm th}=\frac{J_{\rm th}}{|v_{\rm th}|},
\label{eq:mound_depth}
\end{equation}
with $b=\tan\Theta_1$ for a filled cone and $A_0=6.10\times10^{22}$ in cgs units. The velocity $v_{\rm th}=v(R_{\rm th})$ comes from
equation~(\ref{eq:velocity}), so the solution depends on $\dot M$, $\Theta_1$, $k_\infty$ and $k_0$.

For the best-fit column radii (356 and 102\,m) and $k_0=0$, the equations give a mound height of 49 and 6.9\,m and a mound temperature of
1.93 and 4.6\,keV in the two configurations (Table~\ref{tab:checks}). These values agree with the 41 and 6.5\,m and the 1.9 and 4.4\,keV
reported in Section~\ref{subsec:disc_bb}, which confirms that the equations reproduce the best-fit point. The reported heights require
$k_0\simeq0.012$ in both configurations, and the temperature barely depends on $k_0$ in this range. The mound velocity reaches
$v_{\rm th}=0.019c$ and $0.029c$, so the flow is almost stopped at the top of the mound. A mound above the surface exists only if
$k_0\la0.03$ (gas-mediated) or $\la0.05$ (radiative). Larger values leave the equations without a solution, and BW22 then place the mound
as a thin hot spot at $y_{\rm th}=1$. The posterior median $k_0\simeq0.03$ of the gas-mediated configuration lies at this threshold, so
the mound described in Section~\ref{subsec:disc_bb} applies to only part of the posterior.

\begin{table}
\caption{Consistency checks of the best fits against the BW22 structure equations (Section~\ref{subsec:checks}). The mound quantities use the
column radius of the best fit and the posterior median of $\dot M$. The critical luminosity uses the median $r_0$ and the $\sigma_\parallel$
limit of Table~\ref{tab:coluna}, and $L_{\rm acc}$ equals $6.6\times10^{37}$ and $7.1\times10^{37}$\,erg\,s$^{-1}$ for the two configurations.}
\label{tab:checks}
\begin{ruledtabular}
\begin{tabular}{lcc}
Quantity & gas-mediated & radiative \\
\hline
\multicolumn{3}{l}{\textit{Thermal mound (equations~\ref{eq:mound_energy} and~\ref{eq:mound_depth})}}\\
$z_{\rm th}$ for $k_0=0$ (m); reported & 49; 41 & 6.9; 6.5 \\
$kT_{\rm th}$ for $k_0=0$ (keV); reported & 1.93; 1.9 & 4.6; 4.4 \\
$k_0$ that gives the reported $z_{\rm th}$ & 0.012 & 0.012 \\
largest $k_0$ with a mound & 0.03 & 0.05 \\
$v_{\rm th}/c$ & 0.019 & 0.029 \\
\multicolumn{3}{l}{\textit{Impact energy and blackbody}}\\
$k_0$ needed for $k_0^2L_{\rm acc}=L_{\rm bb}$ & 0.26 & 0.29 \\
$L_{\rm bb}/(k_0^2L_{\rm acc})$ at $k_0=0.012$ & 460 & 630 \\
\multicolumn{3}{l}{\textit{Critical luminosity (equation~\ref{eq:lcrit})}}\\
$L_{\rm crit}$ for the $\sigma_\parallel$ limit (erg\,s$^{-1}$) & $>4.8\times10^{38}$ & $>3.7\times10^{37}$ \\
$L_{\rm crit}/L_{\rm acc}$ (limit; median $\sigma_\parallel$) & $>7.3$; 190 & $>0.52$; 9.2 \\
$\sigma_\parallel/\sigma_{\rm T}$ for $L_{\rm crit}=L_{\rm acc}$ & $6.8\times10^{-4}$ & $4.9\times10^{-5}$ \\
\multicolumn{3}{l}{\textit{Vacuum polarization (equation~\ref{eq:evac})}}\\
$n_{\rm e}$ at the top of the mound (cm$^{-3}$) & $9\times10^{22}$ & $8\times10^{23}$ \\
$\epsilon_{\rm vac}$ (keV) & 7.7 & 22 \\
$\sigma_\perp/\sigma_{\rm T}$ (median) & $\simeq30$ & $\simeq2$ \\
\end{tabular}
\end{ruledtabular}
\end{table}

\subsubsection{Energy available for the blackbody}

The impact of the flow cannot power the additional blackbody in the best fits. The kinetic power at the surface equals
$\tfrac12\dot Mv_*^2=k_0^2L_{\rm acc}$, because $v_*=k_0v_{\rm ff}$. The blackbody radiates $L_{\rm bb}=4.4\times10^{36}$ and
$5.9\times10^{36}$\,erg\,s$^{-1}$, so the impact would need $k_0=0.26$ and 0.29 to supply it. At $k_0\simeq0.012$ the impact supplies a
factor of 460 to 630 less. The posterior does not exclude these larger values of $k_0$: it extends to $k_0\simeq0.25$ at the 84th
percentile in the gas-mediated configuration. BW22, however, already assign the kinetic power of the flow to the mound, whose seed
luminosity equals $\tfrac12\dot Mv_{\rm th}^2$ ($5.7\times10^{34}$ and $1.5\times10^{35}$\,erg\,s$^{-1}$ here, equal to the seed
luminosities of Section~\ref{subsec:disc_bb}). A blackbody powered by the impact would duplicate that power and would not add the
$\simeq7$ per cent that the total energy budget requires. This check therefore supports an origin of the blackbody that is separate from
the impact energy: heating of the surface by the column, or matter that lands outside the column.

\subsubsection{Critical luminosity}

The fitted column radius and parallel cross-section imply a critical luminosity through the relation that BW22 use (their equation~1),
\begin{equation}
L_{\rm crit}=L_{\rm E}\,\frac{\pi r_0^2}{4\pi R_*^2}\,\frac{\sigma_{\rm T}}{\sigma_\parallel},
\label{eq:lcrit}
\end{equation}
where $L_{\rm E}=1.8\times10^{38}$\,erg\,s$^{-1}$ is the Eddington luminosity for $M_*=1.4\,M_\odot$. BW22 associate a gas-mediated shock with
$L_X<L_{\rm crit}$ and a radiative shock with $L_X\ga L_{\rm crit}$. Because $\sigma_\parallel$ has only an upper limit,
equation~(\ref{eq:lcrit}) gives only lower limits on $L_{\rm crit}$ (Table~\ref{tab:checks}). The gas-mediated column has
$L_{\rm crit}>4.8\times10^{38}$\,erg\,s$^{-1}$, more than seven times the accretion luminosity, so it satisfies its own condition for every
allowed $\sigma_\parallel$. The radiative column has $L_{\rm crit}>3.7\times10^{37}$\,erg\,s$^{-1}$, which equals $0.52L_{\rm acc}$, and it
reaches $L_{\rm crit}\leq L_{\rm acc}$ only if $\sigma_\parallel\ga5\times10^{-5}\sigma_{\rm T}$. That value lies within a factor of two of
the upper limit and about ten times above the posterior median. If two columns share the luminosity, the ratios $L_{\rm crit}/L_{\rm acc}$
double.

The two shock types therefore meet the BW22 condition to different degrees: the gas-mediated column meets it comfortably, and the radiative
column meets it only in the upper tail of its posterior. The observed turnover of the cyclotron-line energy points the other way.
\citet{Kong2021} place the critical luminosity at $\simeq6$--$7\times10^{37}$\,erg\,s$^{-1}$, close to $L_{\rm acc}$. For the gas-mediated
column this value would need $\sigma_\parallel\simeq7\times10^{-4}\sigma_{\rm T}$, seven times above the upper limit, whereas the radiative
column needs $\sigma_\parallel\simeq5\times10^{-5}\sigma_{\rm T}$, which the posterior allows. Neither configuration satisfies both criteria
at the median of its posterior, so this check does not select one of them. Equation~(\ref{eq:lcrit}) is also approximate, since it was
derived for a cylinder and treats $\sigma_\parallel$ as a single effective value.

\subsubsection{Vacuum polarization and the perpendicular cross-section}

BW22 explain the very different values of $\sigma_\perp$ in Her~X-1 and X~Persei through the vacuum-polarization energy,
\begin{equation}
\epsilon_{\rm vac}=1.32\left(\frac{n_{\rm e}}{10^{20}\,{\rm cm^{-3}}}\right)^{1/2}\left(\frac{B}{10^{12}\,{\rm G}}\right)^{-1}{\rm keV}.
\label{eq:evac}
\end{equation}
Vacuum polarization is negligible for photons well below $\epsilon_{\rm vac}$, and it raises the cross-section of extraordinary-mode photons
above the Thomson value when $\epsilon\ga\epsilon_{\rm vac}$. The perpendicular cross-section therefore stays close to $\sigma_{\rm T}$ when
$\epsilon_{\rm vac}$ is high (Her~X-1, $\sigma_\perp/\sigma_{\rm T}=0.54$) and becomes strongly super-Thomson when it is low (X~Persei, 848).

Equation~(\ref{eq:evac}), evaluated for \AFO\ with the density at the top of the mound and $B=5.25\times10^{12}$\,G, gives
$n_{\rm e}\simeq9\times10^{22}$ and $8\times10^{23}$\,cm$^{-3}$ and $\epsilon_{\rm vac}\simeq7.7$ and 22\,keV in the gas-mediated and
radiative configurations. With the densities that BW22 quote ($10^{24}$ and $10^{18}$\,cm$^{-3}$ at the base of the column) and their
fields, the same equation gives $\simeq40$\,keV for Her~X-1 and $\simeq0.04$\,keV for X~Persei, against the $\sim100$ and $\sim0.1$\,keV
that BW22 quote. The four sources line up in the same order in $\epsilon_{\rm vac}$ and in $\sigma_\perp$ (X~Persei, gas-mediated \AFO,
radiative \AFO, Her~X-1; $\sigma_\perp/\sigma_{\rm T}=848$, $\simeq30$, $\simeq2$, 0.54), which agrees with the explanation of BW22.
The test remains weak: it uses four points, two of them order-of-magnitude values from BW22, and the posterior of $\sigma_\perp$ for
\AFO\ spans about 0.8\,dex.

\subsubsection{Summary of the checks}

The four checks give a consistent but limited picture. The best fits have a nearly stopped flow at the mound ($k_0\simeq0.01$), the impact
cannot power the additional blackbody, the cross-sections follow the vacuum-polarization trend of BW22, and the critical-luminosity
relation disagrees with the observed turnover for the gas-mediated column. The spectrum leaves $k_0$, $y_{\rm top}$ and $\xi$
unconstrained, so these results hold for the best-fit point, and future work should propagate them through the posterior. A full
hydrodynamic check, as in section~9 of BW22, would need the radiation-pressure profile and a choice of proton--electron coupling, which
remains ambiguous at $L\sim L_{\rm crit}$.

\subsection{What the spectrum determines}
\label{subsec:determines}

Near the critical luminosity, BW22 plus a surface blackbody describes the spectrum of \AFO\ to the precision of the data, and the energy
budget of the column closes. The electron temperature proves robust: $\log T_{\rm e}$ stayed within 7.92--7.96 in all fits, which include
BW22 alone, different treatments of the line, the discrepancy term, and the blackbody in both shock configurations. The energy budget
mainly sets the accretion rate. The spectrum cannot tell a radiative from a gas-mediated shock, and the column geometry, $\psi$ and the
cross-sections depend on that choice. In both cases the column is narrow, with $r_0\sim0.1$--0.3\,km, and the parallel cross-section lies
well below the Thomson value, $\sigma_\parallel<10^{-4}\sigma_{\rm T}$, and below the value that BW22 found for Her~X-1. These data do not
constrain the height of the column, the impact speed or the diffusion parameter.

\subsection{Limitations}
\label{subsec:limitations}

The analysis has several limitations. It covers a single epoch, and it fixes the neutron-star mass and radius, the field strength in the
cyclotron seed term and $N_{\rm H}$. The 1 per cent systematic error is a choice, and $\chi^2/\nu=0.84$ suggests that it is generous; a
smaller value would give more weight to the high-statistics groups below 20\,keV. The radiative configuration did not reach the sampling
criterion. The ranges of $\alpha$, $y_{\rm top}$ and, in the gas-mediated configuration, $k_0$ truncate their posteriors. The dispersion of
the BW22 parameters between different treatments of the cyclotron line remains unmeasured with the final model.

The model itself imposes further limits. BW22 include special relativity only to first order in $v/c$ and no general relativity, whereas
the free-fall speed at the surface reaches $\sim0.64c$ for $R_*=10$\,km. The present fit applies the gravitational redshift only to the
cyclotron line and to the blackbody. The model also assumes isothermal electrons, a conical column and average cross-sections in place of
the energy-dependent and polarization-dependent ones. It describes the phase-averaged spectrum as the sum of wall and top emission, without
the viewing geometry. Finally, developers tested the model on Her~X-1 ($L\sim10^{37}$\,erg\,s$^{-1}$) and X~Persei
($L\sim10^{34}$\,erg\,s$^{-1}$), and \AFO\ lies between them, in the regime that BW22 describe as more complex. The blackbody describes the
surface emission around the column phenomenologically and does not model it, and the consistency checks of Section~\ref{subsec:checks} are
algebraic and cover only the best-fit point. Several \nustar\ observations of the 2020 outburst, at different luminosities, would test
whether the column parameters and the blackbody evolve as the interpretation above predicts.

%% ---------------------------------------------------------------------------------------------------------------------------
\section{Conclusions}
\label{sec:conclusions}

The BW22 accretion-column model, fitted to the \nustar\ spectra of \AFO\ at a luminosity close to the critical value, yields the
following results.
\begin{enumerate}
\item The best fits of BW22 found, folded through the \nustar\ response over 3--79\,keV, with the cyclotron line fitted and the
accretion rate tied to the luminosity, leave a one per cent excess at 5--12\,keV.
\item A blackbody from two spots of $\simeq0.5$\,km at $kT_\infty\simeq3$\,keV, carrying $\simeq7$ per cent of the accretion luminosity,
removes the excess ($\chi^2=850$ for 1027 groups, residuals below 0.5 per cent). It differs from the thermal-mound seed photons of BW22
and represents emission from the stellar surface around the column, which BW22 exclude by construction.
\item The spectrum does not distinguish a radiative from a gas-mediated shock. The electron temperature, $kT_{\rm e}=7.8\pm0.4$\,keV, the
accretion rate, $(3.6\pm0.4)\times10^{17}$\,g\,s$^{-1}$, and the cyclotron line, at $46.4\pm0.6$\,keV with a width of 15\,keV, do not depend
on that choice.
\item The shock type changes the column radius, $\simeq0.3$ or $\simeq0.09$\,km, and the Comptonization parameter. The parallel
cross-section stays below $10^{-4}\sigma_{\rm T}$ in both cases.
\item Algebraic checks of the best fits against the BW22 structure equations reproduce the reported mound and imply a small impact speed,
$k_0\simeq0.01$, which cannot power the additional blackbody. The critical-luminosity relation of BW22 places the gas-mediated column far
below the critical luminosity, and it places the radiative column near it only if $\sigma_\parallel$ lies close to its upper limit. The
checks do not select a shock type.
\end{enumerate}

\appendix*
\section{Sampling diagnostics}
\label{app:sampling}

Each configuration has two final IMIS stages, drawn independently from the frozen mixture with different seeds. Each stage serves as an
independent estimate of the posterior, and the comparison covers the posterior means of 15 quantities, with the weights normalized within
each stage. The quantities are the eight BW22 parameters in the sampled variables (for example $\ln\Theta_1$), $E_{\rm cyc}$,
$\sigma_{\rm cyc}$, $kT_\infty$, $R_{\rm bb}$, $L_{\rm bb}/L_{\rm acc}$, $\bar\sigma$ and $\sigma_\perp$. Table~\ref{tab:finais}
summarizes the comparison. The largest difference reaches 1.4 times the combined Monte Carlo error and at most 0.27 posterior standard
deviations. A Gelman--Rubin statistic from the two stages, $\hat R=[1+\Delta^2/(2s^2)]^{1/2}$, where $\Delta$ is the difference of the
means and $s$ the posterior standard deviation, reaches at most 1.010 (gas-mediated) and 1.018 (radiative). Both values fall below the
threshold of 1.05 that the protocol set for the MCMC, and the gas-mediated value also meets the stricter threshold of 1.01 that
\citet{Vehtari2021} recommend.

\begin{table}
\caption{Agreement between the two final IMIS stages, over 15 quantities.}
\label{tab:finais}
\begin{ruledtabular}
\begin{tabular}{lcc}
 & gas-mediated & radiative \\
\hline
ESS of each stage & 385; 242 & 86; 48 \\
$\hat k$ of each stage & 0.46; 0.52 & 0.62; 0.59 \\
max $|\Delta|$/Monte Carlo error & 1.36 ($\log\dot M$) & 1.14 ($\psi$) \\
max $|\Delta|/s$ & 0.20 ($\ln\Theta_1$) & 0.27 ($\log T_{\rm e}$) \\
max $\hat R$ between stages & 1.010 & 1.018 \\
\end{tabular}
\end{ruledtabular}
\end{table}

The discarded pseudo-marginal MCMC of the radiative configuration (60 chains, 1440 steps after adaptation) gave $\hat R=1.15$ and a
minimum ESS of 261, with the worst mixing in $\log k_0$. Its posterior medians agree with the importance-sampling results. For example,
the MCMC gives $R_{\rm bb}=0.555$\,km and $kT_\infty=3.21$\,keV, against 0.563\,km and 3.17\,keV from IMIS with the same priors.

\begin{acknowledgments}
This work was financed in part by the Coordena\c{c}\~ao de Aperfei\c{c}oamento de Pessoal de N\'ivel Superior -- Brasil (CAPES) -- Finance
Code 001. J.G.C. is grateful for the support of FAPES (1020/2022, 1081/2022, 976/2022, 332/2023), CNPq (306018/2025-0), and FAPESP (grant
No. 2021/01089-1). R.C.R.L. thanks SciCom-UFES for the computational allocation. This research used data from the \nustar\ mission, a project
led by the California Institute of Technology, managed by the Jet Propulsion Laboratory and funded by NASA, and software provided by the
High Energy Astrophysics Science Archive Research Center (HEASARC).
\end{acknowledgments}

\section*{Data Availability}

The \nustar\ data are public in the HEASARC archive (ObsIDs 90601336002 and 90601336003). The authors will share the posterior samples and
the analysis code, including the script of the consistency checks, on reasonable request to the corresponding author.

\bibliography{refs}

\end{document}